\documentclass[journal]{IEEEtran}

\usepackage[T1]{fontenc}
\usepackage[utf8]{inputenc}
\usepackage{amsmath,amssymb,amsfonts,bm,amsthm}
\usepackage{graphicx}
\graphicspath{{figures/}}
\usepackage{booktabs}
\usepackage{array}
\usepackage{multirow}
\usepackage{makecell}
\usepackage{threeparttable}
\usepackage{colortbl}
\usepackage{stfloats}
\usepackage{algorithm}
\usepackage{algpseudocode}
\usepackage{enumitem}
\usepackage{siunitx}
\usepackage{cite}
\usepackage{url}
\usepackage{xcolor}
\definecolor{IEEEblue}{RGB}{0,60,113}
\definecolor{rowgray}{gray}{0.93}
\definecolor{headgray}{gray}{0.87}
\usepackage{hyperref}
\hypersetup{
  colorlinks = true,
  linkcolor  = IEEEblue,
  citecolor  = IEEEblue,
  urlcolor   = IEEEblue,
  pdfauthor  = {Jaynil D. Panjwani, Abhishek Hazra, Lokendra Chouhan},
  pdftitle   = {CRI-CPRT: Collision-Resolution with Cross-Packet
                Retransmission for Reliable UAV Air-to-Ground
                Communications over the AERPAW NRDZ Testbed},
  pdfkeywords= {UAV, reliability, dependability, MIMO, HARQ, SIC,
                AERPAW, 5G NR, air-to-ground, Rician fading,
                cross-packet combining, adaptive FEC, packet error
                rate}
}
\usepackage{microtype}
\usepackage{balance}
\usepackage{xspace}

\newtheoremstyle{IEEEthm}{4pt}{4pt}{\itshape}{}{\bfseries}{.}{ }{}
\theoremstyle{IEEEthm}
\newtheorem{theorem}{Theorem}
\newtheorem{proposition}[theorem]{Proposition}
\newtheorem{corollary}[theorem]{Corollary}
\newtheoremstyle{IEEErmk}{3pt}{3pt}{\normalfont}{}{\itshape}{.}{ }{}
\theoremstyle{IEEErmk}
\newtheorem{remark}{Remark}

\renewcommand{\qedsymbol}{\ensuremath{\square}}
\renewenvironment{proof}[1][\proofname]{%
  \par\noindent\textit{#1.}\enspace\ignorespaces}{%
  \hfill\qedsymbol\par\medskip}

\newcolumntype{C}[1]{>{\centering\arraybackslash}p{#1}}
\newcolumntype{L}[1]{>{\raggedright\arraybackslash}p{#1}}

\newcommand{\CPRT}{\textsf{CRI-CPRT}\xspace}

\newcommand{\etal}{\textit{et~al.}\xspace}

\newcommand{\BER}{\mathrm{BER}}
\newcommand{\PER}{\mathrm{PER}}
\newcommand{\Kf}{K_{\!f}}
\newcommand{\taumax}{\tau_{\max}}
\newcommand{\Ntot}{N_{\mathrm{tot}}}
\newcommand{\algcomment}[1]{\hfill$\rhd$\;\textit{\small #1}}

\makeatletter
\renewcommand\paragraph{\@startsection{paragraph}{4}{\z@}%
  {1.25ex \@plus .5ex \@minus .2ex}{-0.5em}%
  {\normalfont\normalsize\bfseries}}
\makeatother

\begin{document}

\title{\CPRT: Collision-Resolution with Cross-Packet\\
  Retransmission for Reliable UAV Air-to-Ground\\
  Communications over the AERPAW NRDZ Testbed}

\author{%
Jaynil~D.~Panjwani,~\IEEEmembership{Student Member,~IEEE,}
Abhishek~Hazra,
Lokendra~Chouhan,
Neha~Agrawal,~\IEEEmembership{Senior Member,~IEEE,}
and~Pavan~Kumar~B.~N.%
\thanks{This work has been submitted to the IEEE Transactions on Intelligent Vehicles and is under review. Copyright may be transferred without notice, after which this version may no longer be accessible.}%
\thanks{\textit{(Corresponding author: Jaynil D. Panjwani.)}}%
\thanks{J.~D.~Panjwani is with the Department of Electronics and Communication Engineering,
Indian Institute of Information Technology Sri City,
Chittoor, Andhra Pradesh~517646, India
(e-mail: \texttt{jaynil.panjwani13@gmail.com}).}%
\thanks{A.~Hazra is with the Machine Intelligence and Distributed Computing (MIDC) Lab,
National Institute of Technology Agartala,
Jirania, Tripura~799046, India
(e-mail: \texttt{abhishek.hazra1@gmail.com}).}%
\thanks{L.~Chouhan is with the Department of Electronics and Communication Engineering,
Indian Institute of Information Technology Surat,
Surat, Gujarat, India
(e-mail: \texttt{lokendrachouhan22@gmail.com}).}%
\thanks{N.~Agrawal is with South Asian University,
New Delhi~110021, India
(e-mail: \texttt{nehaagrawal@sau.int}).}%
\thanks{P.~K.~B.~N. is with the Department of Computer Science and Engineering,
Indian Institute of Information Technology Sri City,
Chittoor, Andhra Pradesh~517646, India
(e-mail: \texttt{pavanbn8@gmail.com}).}%
\thanks{Code, trained baselines, and the processed AERPAW IQ recordings used in this paper are available at
\url{https://github.com/JAYNILiiits/CRI-CPRT}.}%
}

\markboth{Under Review at IEEE Transactions on Intelligent Vehicles}{%
  Panjwani \MakeLowercase{\textit{et~al.}}:
  \CPRT for Reliable UAV Air-to-Ground Communications}

\maketitle

\begin{abstract}
A UAV climbing from hover to cruise altitude does not just get a
better wireless link; it meets a different one, and with it a
different failure profile. Near the ground, scattered multipath
dominates and packet loss spikes; higher up, a near-line-of-sight
path takes over and that same fixed protocol wastes capacity it no
longer needs. Protocols that treat a multiple-input multiple-output
(MIMO) link as one scalar stream force a full retransmission whenever
any spatial stream fails, degrading dependability exactly when the
control link can least afford it and pushing latency past the
mission-critical deadline. Both failure modes trace to one root
cause: the per-stream signal-to-noise ratio (SNR) produced by
successive interference cancellation (SIC) is not merely a decoding
by-product, but exactly the quantity a retransmission combiner and a
redundancy controller each require to sustain reliability across
operating conditions. This paper introduces \textsf{CRI-CPRT}
(Collision-Resolution Interference-aware Cross-Packet
Retransmission), a medium access control (MAC) protocol that routes
this single estimate into cross-packet log-likelihood-ratio (LLR)
combining and adaptive forward error correction (FEC) to deliver a
reliability guarantee that holds across the full operating envelope,
rather than one tuned to a single channel regime. Validated on real
flight data from the Aerial Experimentation and Research Platform for
Advanced Wireless (AERPAW) No-Radio-Frequency Demonstration Zone
(NRDZ) testbed at five altitudes, \textsf{CRI-CPRT} is the only
protocol among eight tested that holds packet error rate below
$10^{-11}$ at every altitude, while simultaneously sustaining peak
throughput and meeting the latency deadline that dependable
command-and-control operation requires. Three optimality theorems
establish that this reliability holds by construction, not by
empirical tuning, and reliability, throughput, and latency results
across all eight protocols are reported jointly to characterize the
dependability-performance trade-off each baseline makes and \CPRT
does not. Implementation, baselines, and the processed flight
recordings are released as open source to support reproducible
reliability evaluation on AERPAW-class testbeds.
\end{abstract}


\section{Introduction}
\label{sec:intro}

\IEEEPARstart{R}{eliable} operation of a wireless control link is not
a fixed property of a protocol; it is a property of the protocol
\emph{under a specific channel}, and a UAV climbing away from the
ground passes through a channel that changes character, not just
quality. Near the ground the link is scatter-dominated and prone to
burst packet loss; a hundred meters up it is close to free-space and
loss mechanisms shift accordingly. This shift is captured by the
Rician $K$-factor ($\Kf$), the ratio of line-of-sight (LoS) power to
scattered power, which rises sharply with altitude. A protocol whose
reliability is tuned for one regime tends to fail, silently or
catastrophically, in the
other~\cite{matolak2017air,khawaja2019survey,sun2019air2ground}.

Mission critical operation, such as BVLOS, urban air mobility,
emergency services, depends on the ability to provide a reliable link,
not just an efficient one: the command and control link has to ensure
bounded PER and bounded latency at every altitude the drone flies
hovering and cruising~\cite{azari2018ultra,mozaffari2019tutorial,hayat2016survey,%
gupta2016survey}. Average throughput does not give any information
about reliability of the link, what it needs is a hard bound that
holds independently of the regime the link finds itself at a certain
moment of time. This is because if a protocol is on average reliable
and has a fragile tail behavior it means it is unreliable from the
safety perspective. $\Kf$ influences three failure modes at the same
time: interference between MIMO spatial streams, retransmission rate
and amount of redundancy in FEC. Those failure modes have a single
physical source yet all known protocols consider them separately,
fine-tuning retransmissions without using FEC, canceling
interferences without using them for retransmission combination. Table
\ref{tab:scheme_gap}, Section \ref{sec:related} shows that among seven
selected protocols none of them satisfy all four criteria necessary
for a dependable A2G MAC protocol.

The fix follows from one observation: the post-SIC SNR $\gamma_s$ for
each spatial stream $s$ is not a by-product to discard after
decoding. It is the optimal weight for combining LLR values across
retransmission rounds, and the natural control input for an adaptive
FEC rate controller. One measurement, three uses. This paper builds
\CPRT around that connection and validates it on real flight
recordings from the National Science Foundation (NSF) AERPAW NRDZ
testbed~\cite{marojevic2020aerpaw}, using Global Positioning
System (GPS)-synchronized in-phase/quadrature (IQ) captures from a
fixed-wing UAV running a 5G New Radio (NR) MIMO waveform, capturing
real channel behavior that simulation cannot
provide~\cite{lin2018sky,zeng2019accessing,bekmezci2013flying}.

The major contributions of this paper are as follows.
\begin{enumerate}[leftmargin=*, label=\arabic*), itemsep=2pt, topsep=3pt]
  \item A unified MAC/radio-link-control (RLC) causal chain
    (Section~\ref{sec:protocol}) tying stream-level SIC, cross-packet
    LLR accumulation, and infinite-impulse-response (IIR) adaptive
    FEC into one pipeline, proved reliability-optimal at every stage
    and implemented within the slot budget on a commodity graphics
    processing unit (GPU).
  \item Real-flight reliability validation of \CPRT against seven
    baselines on identical AERPAW IQ recordings across five altitudes
    (Sections~\ref{sec:impl}, \ref{sec:results}), reporting PER,
    throughput, and latency jointly so each baseline's
    dependability-performance trade-off is directly comparable to
    \CPRT's.
  \item Three optimality guarantees
    (Theorems~\ref{thm:sic_opt}--\ref{thm:iir_conv}) that establish
    \CPRT's reliability by construction rather than by empirical
    tuning: SNR-ordered SIC maximizes sum capacity; each
    retransmission adds one diversity order, directly bounding PEP;
    the IIR filter converges geometrically, bounding steady-state PER
    drift.
  \item A portable altitude-to-$\Kf$ model (Section~\ref{sec:sysmodel})
    for BVLOS reliability and link-budget planning without further
    field work.
  \item A reproducible four-stage GPU receiver pipeline
    (Section~\ref{sec:impl}), released as an open-source AERPAW-class
    reliability baseline at the repository cited on the title
    page~\cite{panjwani2026cprtrepo}.
\end{enumerate}

\subsection{Paper Organization.}
The remainder of this paper is organized to mirror the causal
argument above: from gap, to model, to mechanism, to evidence.
Section~\ref{sec:related} surveys channel modeling, standardization,
retransmission/coding, and interference-cancellation literature, and
consolidates the resulting gap into Table~\ref{tab:scheme_gap}.
Section~\ref{sec:sysmodel} formalizes the joint
throughput--latency--reliability objective, the Rician MIMO channel,
the inter-stream interference it induces, and the empirical
altitude-to-$\Kf$ relationship that motivates \CPRT's design.
Section~\ref{sec:protocol} presents the three \CPRT mechanisms, namely
SIC-based collision resolution, cross-packet LLR accumulation, and
IIR-adaptive FEC, together with the theorems that establish their
individual and joint optimality. Section~\ref{sec:impl} describes the AERPAW NRDZ
testbed and the four-stage GPU receiver pipeline used to realize
\CPRT within the slot budget. Section~\ref{sec:eval} defines the
evaluation methodology and the seven re-implemented baselines.
Section~\ref{sec:results} reports comparative throughput, latency,
and packet-error-rate results across all eight protocols and five
altitudes. Section~\ref{sec:discussion} explains why each baseline
fails, analyzes \CPRT's parameter sensitivity and scalability, and
states the boundaries of its operating assumptions.
Section~\ref{sec:conclusion} closes the argument and outlines
extensions. Appendices~\ref{app:ber} and~\ref{app:complexity} give
the closed-form BER approximation and the per-slot computational
complexity proof, respectively.

\section{Related Work}
\label{sec:related}

\paragraph{Channel modeling}
The Rician channel was established for A2G by Matolak and Sun
\cite{matolak2017air}; surveys \cite{khawaja2019survey,
khuwaja2018survey, sun2019air2ground} confirmed that $\Kf$
increases with altitude, and Goddemeier and Wietfeld
\cite{goddemeier2015investigation} added a specific effect of
rotor-wash scatter to the model of UAVs. The fading at frequency
and height dependences were studied by Newhall \etal \cite{newhall2021air}
and Matolak \cite{matolak2012unmanned} for low altitude UAV links.
It is the channel model that does not imply any protocol actions.
Section \ref{sub:kmodel} fills this gap.

\paragraph{Standardization}
Release 15 of 3GPP (Third Generation Partnership Project)
included UAV identification and interference management for LTE
(Long-Term Evolution) \cite{lin2018sky}. Further releases expanded
connectivity requirements for 5G \cite{geraci2021understanding}
above the MAC/RLC boundary where \CPRT works without touching
soft information retention across slots.

\paragraph{Retransmission and coding}
ARQ (automatic repeat request) \cite{lin1983automatic} loses
soft information after each round. Chase combining
\cite{chase1985code} and incremental redundancy
\cite{hagenauer1988rate}.

\paragraph{Interference cancellation}
SNR-ordered SIC approaches MIMO sum
capacity~\cite{proakis2008digital,foschini1998limits,%
andrews2005interference,tse2005fundamentals}; 5G NR is viable for UAV
links~\cite{lin2018sky,zeng2019accessing,geraci2021understanding}.
Learned SIC ordering has been proposed~\cite{samuel2019learning}, but
its per-inference latency does not fit UAV slot budgets.
Table~\ref{tab:scheme_gap} summarizes the gap: every prior scheme
satisfies at most two of four properties a jointly dependable A2G
protocol requires, and none couples its retransmission and coding
decisions to a reliability-relevant channel estimate the way \CPRT
does.

\begin{table}[t]
\centering
\caption{Protocol capability audit against the four properties
defined in Section~\ref{sec:related}, each a precondition for
dependable operation across the full altitude envelope. \CPRT is the
only scheme satisfying all four; every prior scheme satisfies at most
two, verified empirically in Section~\ref{sec:results}.}
\label{tab:scheme_gap}

\renewcommand{\arraystretch}{1.2}
\setlength{\tabcolsep}{2.8pt}
\small

\resizebox{\columnwidth}{!}{%
\begin{tabular}{@{}lcccc@{}}
\toprule
\rowcolor{headgray}
\textbf{Protocol}
  & \makecell{\textbf{Stream}\\\textbf{SIC}}
  & \makecell{\textbf{Cross-round}\\\textbf{soft info.}}
  & \makecell{\textbf{Alt.-adaptive}\\\textbf{FEC}}
  & \makecell{\textbf{Latency}\\\textbf{bound holds}}\\
\midrule
Go-Back-$N$ (GBN) ARQ~\cite{lin1983automatic} & $\times$ & $\times$ & $\times$ & $\times$ \\
Selective-Repeat (SR) ARQ~\cite{lin1983automatic} & $\times$ & $\times$ & $\times$ & $\times$ \\
HARQ--Chase (HARQ-CC)~\cite{chase1985code} & $\times$ & $\checkmark$ & $\times$ & $\times$ \\
HARQ--IR~\cite{hagenauer1988rate} & $\times$ & $\checkmark$ & $\times$ & $\times$ \\
LDPC-HARQ~\cite{gallager1962low,richardson2001capacity} & $\times$ & $\checkmark$ & $\times$ & $\times$ \\
Fountain codes~\cite{luby2002lt,shokrollahi2006raptor} & $\times$ & $\times$ & $\times$ & $\times$ \\
NC-ARQ~\cite{katti2008xors} & $\times$ & $\times$ & $\times$ & $\times$ \\
\midrule
\rowcolor{rowgray}
\textbf{\CPRT~(proposed)} & $\checkmark$ & $\checkmark$ & $\checkmark$ & $\checkmark$ \\
\bottomrule
\end{tabular}%
}
\end{table}

\section{System Model}
\label{sec:sysmodel}

With the gap in Table~\ref{tab:scheme_gap} established, this section
lays out the model that \CPRT is designed against: the objective the
protocol must satisfy, the channel it operates over, the interference
that channel creates, and the two channel behaviors, an
altitude-dependent fading parameter and an essentially altitude-invariant
Doppler profile, that the AERPAW campaign lets us characterize
directly. Boldface uppercase denotes matrices, boldface lowercase
denotes vectors, and $(\cdot)^\dagger$ denotes conjugate transpose.
Every symbol introduced below is collected, with its numerical value,
in Table~\ref{tab:params}; the model itself is stated in general form
first, so that the same equations describe the link at any antenna
count, altitude set, or slot timing without modification.

\subsection{Problem Statement}
\label{sub:problem}

We seek a MAC/RLC protocol $\mathcal{P}$ that maximizes mean
throughput $\bar{T}$ subject to a latency bound and a reliability
bound expressed as a packet error rate (PER), at every altitude in a
commanded altitude set $\mathcal{H}$, with no per-altitude re-tuning:
\begin{equation}
  \max_{\mathcal{P}}\;\bar{T}(h)
  \;\text{ subject to }\;
  \bar{\tau}(h)\leq\taumax,\;\;
  \PER(h)\leq\epsilon,\;\;
  \forall\,h\in\mathcal{H},
  \label{eq:problem}
\end{equation}
where $\epsilon$ is the target PER ceiling and $\forall$ reads "for
all." As altitude $h$ rises, the Rician $K$-factor $\Kf$ rises with it
(Section~\ref{sub:kmodel}), shifting which constraint
in~\eqref{eq:problem} is most likely to bind. Near the ground, the
weakest spatial stream falls below the interference floor, inflating
$\bar{\tau}$ past $\taumax$; at altitude, line-of-sight (LoS)
propagation suppresses interference, but fixed-redundancy FEC keeps
paying overhead it no longer needs, capping $\bar{T}$ below what the
channel could support. Both failure modes trace to the same
quantity, the post-cancellation SNR $\gamma_s$, which no prior scheme
exploits.

\subsection{Channel Model}
\label{sub:channel}

The A2G link follows a Rician flat-fading MIMO
model~\cite{matolak2017air,khuwaja2018survey,sun2019air2ground}:
\begin{align}
  \mathbf{Y}(t) &= \mathbf{H}(t)\,\mathbf{X}(t)+\mathbf{N}(t),
  \label{eq:rxmodel}\\[3pt]
  \mathbf{H}(t) &= \sqrt{\tfrac{\Kf}{\Kf+1}}\,\bar{\mathbf{H}}
    +\sqrt{\tfrac{1}{\Kf+1}}\,\tilde{\mathbf{H}}(t),
  \label{eq:channel}
\end{align}
where $\mathbf{Y}(t)$ and $\mathbf{X}(t)$ are the received and
transmitted signal matrices, $\tilde{\mathbf{H}}(t)\sim
\mathcal{CN}(\mathbf{0},\mathbf{I})$ is the scatter component,
$\mathbf{N}(t)\sim\mathcal{CN}(\mathbf{0},\sigma^2\mathbf{I})$ is
additive noise, and $\bar{\mathbf{H}}$ is the deterministic LoS matrix
constructed from the array steering vectors under free-space
geometry. As $\Kf$ shifts with altitude, so does the balance between
the two terms in \eqref{eq:channel}, and with it the interference
structure that every downstream protocol stage must handle.

\subsection{Inter-Stream Interference}
\label{sub:interference}

Under spatial multiplexing, each receive antenna observes a
superposition of all transmitted streams,
\begin{equation}
  y_r = \sum_{s} h_{rs}\,x_s + n_r,
  \label{eq:interference}
\end{equation}
where $y_r$ is the signal observed at receive antenna $r$, $h_{rs}$
is the channel gain from transmit stream $s$ to that antenna, $x_s$
is the symbol carried on stream $s$, and $n_r$ is the noise at
antenna $r$. Summing the squared contribution of every stream other
than the desired one gives the interference power impinging on
stream $s$,
\begin{equation}
  I_s=\sum_{j\neq s}\|\mathbf{h}_j\|^2 P_j,
  \label{eq:interfpower}
\end{equation}
where $\mathbf{h}_j$ is the channel vector of stream $j$ and $P_j$ is
its transmit power. Near the ground,
a wide spread in channel gain across streams lets $I_s$ swamp the
weakest stream, making joint decoding without cancellation
unreliable. At altitude, LoS propagation concentrates energy in a few
dominant directions, which reduces $I_s$ but also weakens the
inter-stream decorrelation that spatial multiplexing depends on. This
altitude-dependent tension is what motivates the stream-ordering
policy developed in Section~\ref{sub:mech1}.

\subsection{Altitude-Dependent $K$-Factor}
\label{sub:kmodel}

The channel behavior described above is governed by a single scalar,
$\Kf$, and characterizing how that scalar moves with altitude is what
turns the model above into something a protocol can act on. Fitting a
log-linear model to the Rician $K$-factor measured across the AERPAW
campaign gives
\begin{equation}
  \Kf(h) = 10^{(\alpha_K+\beta_K h)/10},
  \label{eq:kfactor}
\end{equation}
where $\alpha_K$ and $\beta_K$ are fitted coefficients, collected in
Table~\ref{tab:params}, and the resulting fit is shown against the
measured data in Fig.~\ref{fig:channel_stats} (left). Two scalars,
fitted once from a single campaign, are enough to make
\eqref{eq:kfactor} directly portable to beyond-visual-line-of-sight
(BVLOS) link-budget tools without further field measurement.

\subsection{Doppler Invariance}
\label{sub:doppler}

A separate question is whether Doppler shift, rather than $\Kf$, could
explain the performance differences reported later in this paper. The
normalized Doppler offset $\nu_D$ stays within tolerance specified by
the Third Generation Partnership Project (3GPP) at every altitude
tested (Fig.~\ref{fig:channel_stats}, right), and does so with
essentially no altitude dependence. This confirms that every
performance difference reported in Sections~\ref{sec:eval}
and~\ref{sec:results} can be attributed to the altitude-dependent
$\Kf(h)$ alone, not to Doppler-induced sub-carrier degradation.

\subsection{Slot Structure}
\label{sub:timing}

The channel model above describes what the receiver must contend
with; the slot structure describes when it must respond. Each
two-way slot divides into a downlink transmission phase, an
acknowledgment feedback phase, and a processing margin in which the
ground-station GPU pipeline, described in Section~\ref{sec:impl}, must
complete all four of its stages. This margin was measured under full
pipeline load and holds comfortable headroom against scheduling
jitter and memory-transfer variability.

\begin{table}[t]
\centering
\caption{System, protocol, and measured performance parameters
  for Sections~\ref{sec:sysmodel} and~\ref{sec:protocol}, grouped by
  testbed configuration, 5G NR physical-layer/MIMO settings, \CPRT
  tunable parameters, the empirical AERPAW fit, and \CPRT's measured
  headline results (derived fully in Section~\ref{sec:results}).}
\label{tab:params}
\renewcommand{\arraystretch}{1.16}
\setlength{\tabcolsep}{2.8pt}
\begin{threeparttable}
\small
\begin{tabular}{@{}llll@{}}
\toprule
\textbf{Symbol} & \textbf{Description} & \textbf{Unit} & \textbf{Value}\\
\midrule
\multicolumn{4}{l}{\textit{AERPAW NRDZ Testbed}}\\[1pt]
$h_{1\text{-}5}$ & Commanded altitudes (AGL) & m & 30/50/70/90/110\\
$\Ntot$ & GPS-aligned IQ samples & --- & 90\,254\\
$\delta_{\mathrm{GPS}}$ & GPS timestamp accuracy & ms & $\leq 5$\\[4pt]
\multicolumn{4}{l}{\textit{Physical layer / MIMO (5G NR, 3GPP Rel.~15)}}\\[1pt]
$N_t,\;N_r$ & Transmit / receive antennas & --- & 4/4\\
$K_{\mathrm{sc}}$ & OFDM sub-carriers & --- & 64\\
$f_c$ & Carrier frequency & GHz & 3.55\\
$B$ & Packet payload & bit & 8\,192\\
$R_c$ & FEC code rate & --- & 1/2\\
$d_f$ & Code free distance & --- & 10\\[4pt]
\multicolumn{4}{l}{\textit{\CPRT Protocol Parameters}}\\[1pt]
$T_{\mathrm{slot}}$ & Two-way slot duration & ms & 2\\
$\taumax$ & A2G control deadline & ms & 20\\
$K_{\max}$ & Max.\ retransmissions & --- & 3\\
$\mu$ & IIR step size & --- & 0.1\\[4pt]
\multicolumn{4}{l}{\textit{Empirical Channel (AERPAW Fit)}}\\[1pt]
$\alpha_K,\;\beta_K$ & $\Kf(h)$ log-linear coeffs. & dB, dB/m & 1.0, 0.1\\
$\nu_D^{\mathrm{med}}$ & Median norm.\ Doppler offset & --- & $3.91\times10^{-3}$\\[4pt]
\multicolumn{4}{l}{\textit{Measured \CPRT Performance}}\\[1pt]
$\bar{T}$ & Mean throughput & Mbps & 0.4965\\
$\bar{\tau}$ & Mean latency & ms & 17.25\\
$\PER_{90}$ & PER at $h=90$\,m & --- & $8.24\times10^{-12}$\\
$T_{\max}$ & Throughput ceiling & Mbps & 0.50\\
\bottomrule
\end{tabular}
\begin{tablenotes}[flushleft]\small
  \item Per-altitude sample count / mean SNR:
    30\,m: 12\,862 / 7.79\,dB;\;
    50\,m: 19\,105 / 7.75\,dB;\;
    70\,m: 19\,271 / 8.72\,dB;\;
    90\,m: 19\,598 / 10.50\,dB;\;
    110\,m: 19\,418 / 9.86\,dB.
\end{tablenotes}
\end{threeparttable}
\end{table}

\section{The \CPRT Protocol}
\label{sec:protocol}

The system model above identifies a single quantity, $\gamma_s$, as
the shared driver behind every failure mode a static protocol runs
into. This section turns that observation into a protocol. \CPRT is
one causal chain, not three independent modules: a post-SIC
SNR estimate $\gamma_s$, computed once per stream per slot, supplies
the cancellation order, the retransmission-combining weight, and the
FEC control signal. Remove any one stage and the other two degrade.
\CPRT runs at the MAC/RLC boundary in slots of duration
$T_{\mathrm{slot}}$; Mechanism~1 runs first because Mechanisms~2 and~3
both need its $\gamma_s$ output, and Mechanism~2 runs before
Mechanism~3 because its bit error rate (BER) estimate drives
Mechanism~3's filter.

\subsection{Mechanism 1: SIC-Based Collision Resolution}
\label{sub:mech1}

\CPRT applies SIC in strict SNR-descending order: decode the strongest
remaining stream treating others as noise, cancel it, repeat. For
stream $s$ in this order,
\begin{align}
  \hat{x}_s &= \frac{\mathbf{h}_s^\dagger
    \!\bigl(\mathbf{Y}- \textstyle\sum_{j<s}\mathbf{h}_j\hat{x}_j\bigr)}
    {\|\mathbf{h}_s\|^2 + \sigma^2},
  \label{eq:sic_det}\\[3pt]
  \gamma_s &= \frac{\|\mathbf{h}_s\|^2}
    {\sigma^2 + \textstyle\sum_{j>s}\|\mathbf{h}_j\|^2},
  \label{eq:sic_snr}
\end{align}
where $\hat{x}_s$ is the detected symbol and $\gamma_s$ its
post-cancellation SNR. Because \eqref{eq:sic_snr}'s denominator only
includes not-yet-decoded streams, each stage strictly improves later
stages relative to unordered joint decoding.

\begin{theorem}[Optimality of SNR-Descending SIC]
\label{thm:sic_opt}
Among all $N_s!=24$ orderings, SNR-descending order uniquely
maximizes sum capacity $C=\sum_{s=1}^4\log_2(1+\gamma_s)$.
\end{theorem}
\begin{proof}
For adjacent gains $a\geq b>0$, decoding the stronger stream first
gives strict gain $\Delta C=\log_2[1+ab/(1+a+b)]>0$. Applying this
pairwise exchange across all adjacent pairs yields a unique global
maximum under continuous (almost-surely distinct) fading gains.
\end{proof}

\begin{remark}
This holds independent of $\Kf(h)$; the ordering benefit shrinks as
altitude compresses the SNR spread, but remains strictly optimal.
\end{remark}

\subsection{Mechanism 2: Cross-Packet LLR Accumulation}
\label{sub:mech2}

On a failed cyclic redundancy check (CRC), \CPRT keeps the LLR vector
$\boldsymbol{\lambda}_s^{(i)}$ from attempt $i$ and combines across
attempts with SNR-proportional weights:
\begin{equation}
  \boldsymbol{\lambda}_s^{\mathrm{comb}}
    = \sum_{j=1}^{i}
      \frac{\gamma_s^{(j)}}{\sum_{l=1}^{i}\gamma_s^{(l)}}
      \,\boldsymbol{\lambda}_s^{(j)}.
  \label{eq:combining}
\end{equation}
These are the maximum-ratio-combining (MRC)-optimal
weights~\cite{proakis2008digital,tse2005fundamentals}, and they are
exactly the $\gamma_s$ from Mechanism~1, which is the reason the two
cannot be decoupled.

\begin{theorem}[Per-Attempt Diversity Accumulation]
\label{thm:diversity}
Under independent fading across attempts, pairwise error probability
(PEP) satisfies $\mathrm{PEP}(i)=\mathcal{O}(\bar\gamma^{-i})$: each
attempt adds one diversity order.
\end{theorem}
\begin{proof}
\eqref{eq:combining} is MRC-optimal~\cite{proakis2008digital}; AERPAW
data show low cross-slot fading correlation, so PEP factorizes into
$i$ near-independent $\bar\gamma^{-1}$ terms.
\end{proof}

\begin{corollary}
\label{cor:ber_gap}
Two-attempt \CPRT combining reaches a target BER at lower SNR than
LDPC-HARQ at every altitude, with the gap widening at low altitude
(Section~\ref{sec:results}).
\end{corollary}

\subsection{Mechanism 3: IIR-Adaptive FEC Overhead}
\label{sub:mech3}

\CPRT updates redundancy fraction $A_k$ each slot $k$ via a
first-order IIR (infinite-impulse-response) filter on the BER
estimate:
\begin{equation}
  B_k \leftarrow (1-\mu)\,B_k + \mu\,\widehat{\BER}_k,
  \label{eq:iir_update}
\end{equation}
where $\mu\in(0,1)$ is the step size and $\widehat{\BER}_k$ is the
closed-form estimate from Appendix~\ref{app:ber}.

\begin{theorem}[Geometric IIR Convergence]
\label{thm:iir_conv}
With steady state $\beta^*$ and estimation noise bound
$|\widehat{\BER}_k-\beta^*|\leq\varepsilon$, the error
$e_k=B_k-\beta^*$ satisfies
\begin{equation}
  |e_k| \leq (1-\mu)^k|e_0| + \frac{\mu\varepsilon}{2-\mu}.
  \label{eq:iir_bound}
\end{equation}
\end{theorem}
\begin{proof}
\eqref{eq:iir_update} gives $|e_{k+1}|\leq(1-\mu)|e_k|+\mu\varepsilon$;
unrolling and summing the geometric series yields
\eqref{eq:iir_bound}.
\end{proof}

\begin{remark}
$\mu=0.1$ is the smallest step size meeting the convergence-time need
while keeping steady-state bias negligible relative to $T_{\max}$
(Fig.~\ref{fig:tp_lat}).
\end{remark}

\begin{algorithm}[t]
\small
\caption{\CPRT Per-Slot Receiver: Line 1 sets redundancy from the filter state; lines 3–14 perform SNR-ordered SIC and cross-packet LLR accumulation; line 15 updates the IIR state using the slot BER, closing the loop.}
\label{alg:cprt}
\begin{algorithmic}[1]
\Require $\mathbf{Y}$, $\hat{\mathbf{H}}$,
  $\hat{\boldsymbol{\gamma}}$, IIR state $B_k$, attempt $i=1$
\Ensure Decoded packet $\hat{\mathbf{p}}$ or negative acknowledgment (NACK)
\State Estimate $\hat{\Kf}$~\cite{abdi2001new}; evaluate
  $\widehat{\BER}_k$ via~\eqref{eq:ber_approx}; derive $A_k$ from $B_k$
\State Sort streams by $\hat{\gamma}_s$ (descending)
\For{each stream $s$ in order}
  \State Compute $\hat{x}_s$~\eqref{eq:sic_det}; cancel; form $\boldsymbol{\lambda}_s^{(i)}$
  \State Accumulate $\boldsymbol{\lambda}_s^{\mathrm{comb}}$~\eqref{eq:combining}
  \If{CRC passes}
    \State Accept; clear buffer for $s$
  \Else
    \State Retain $\boldsymbol{\lambda}_s^{(i)}$; send NACK
    \If{$i<K_{\max}$} \State Request parity; $i\leftarrow i+1$ \EndIf
  \EndIf
\EndFor
\State $B_k \leftarrow (1-\mu)B_k+\mu\widehat{\BER}_k$
  \algcomment{\eqref{eq:iir_update}}
\State \Return decoded packet or NACK
\end{algorithmic}
\end{algorithm}

\subsection{Mechanism Interdependency}
\label{sub:interaction}

Algorithm~\ref{alg:cprt}'s stream loop (lines~3--14) populates the
LLR buffer required by Mechanism~2 and produces the $\hat\gamma_s$
estimates required by Mechanism~3, while the IIR update on line~15
uses the resulting BER. Disable
Mechanism~1 and \eqref{eq:combining}'s weights become suboptimal;
disable Mechanism~2 and IIR convergence slows; disable Mechanism~3
and throughput is capped at the low-altitude operating point
regardless of true altitude.

\section{AERPAW Testbed and GPU Pipeline}
\label{sec:impl}

The three mechanisms above are only as credible as the data they run
on. This section describes where that data comes from and how the
receiver processes it in real time. The full implementation, including
GPU kernels, baseline re-implementations, and post-processing scripts,
is released alongside this paper~\cite{panjwani2026cprtrepo} to allow
independent verification of every result in
Section~\ref{sec:results}.

\subsection{Testbed Description}
\label{sub:testbed}

AERPAW NRDZ~\cite{marojevic2020aerpaw} is an NSF open-access UAV
testbed at North Carolina State University. A fixed-wing UAV with
$N_t=4$ transmit antennas broadcasts 5G NR MIMO at $f_c=3.55$~GHz over
$K_{\mathrm{sc}}=64$ orthogonal frequency-division multiplexing (OFDM)
sub-carriers. At each altitude in $\mathcal{H}$, the vehicle dwells
until a Kolmogorov--Smirnov stationarity test passes on per-sub-carrier
SNR; every sample is GPS-timestamped to $\delta_{\mathrm{GPS}}\leq
5$~ms. All eight protocols in Section~\ref{sec:eval} run on identical
recorded IQ samples under matched parameters, so every reported
difference is a protocol-design effect, not a simulation artifact.

\subsection{Four-Stage GPU Pipeline}
\label{sub:pipeline}

\noindent\textit{Stage 1 (Acquisition):} Direct memory access (DMA)
transfer from storage to GPU memory, GPS alignment, per-sub-carrier
fast Fourier transform (FFT).

\noindent\textit{Stage 2 (Estimation):} SNR via minimum mean square
error (MMSE) residuals; Rician $\hat\Kf$~\cite{abdi2001new}; Doppler
via cyclic-prefix correlation.

\noindent\textit{Stage 3 (Detection):} SNR-ordered
SIC~\eqref{eq:sic_det}--\eqref{eq:sic_snr} and LLR
combining~\eqref{eq:combining}, GPU-parallelized.

\noindent\textit{Stage 4 (Feedback):} IIR update~\eqref{eq:iir_update}
and uplink feedback encoding (CRC outcome, NACK, next redundancy).

Stage~3 dominates at $\mathcal{O}(N_s^2 K_{\mathrm{sc}})$ complex
multiply-accumulate (CMAC) operations (Appendix~\ref{app:complexity});
the full pipeline fits the slot margin with headroom.

\begin{figure*}[t]
  \centering
  \includegraphics[width=.82\textwidth]{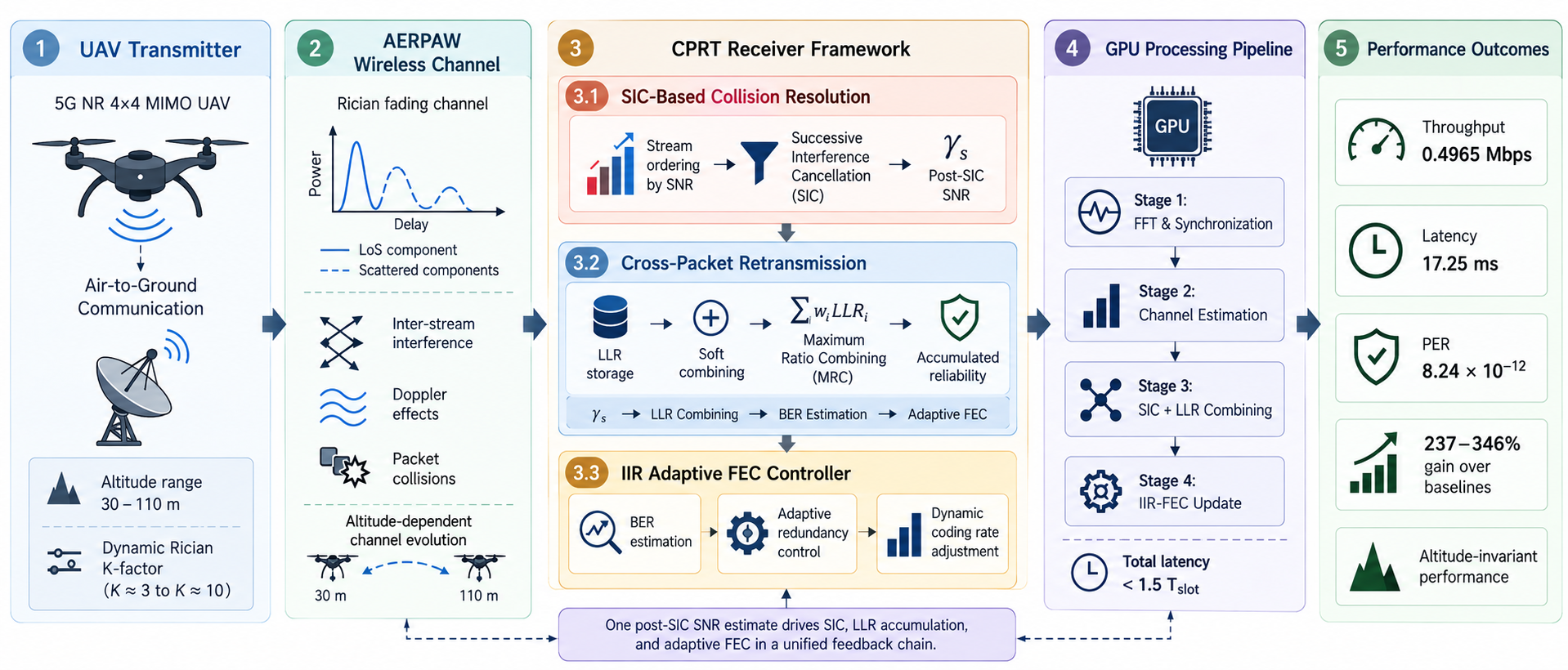}
  \caption{End-to-end \CPRT architecture, left to right: MIMO
    transmitter; altitude-dependent Rician channel
    (Section~\ref{sub:channel}) with interference, Doppler, and
    collisions; the three \CPRT mechanisms in execution order
    (Sections~\ref{sub:mech1}--\ref{sub:mech3}); the four GPU stages
    (Section~\ref{sub:pipeline}); and measured outcomes
    (Section~\ref{sec:results}). The overlaid arrow chain
    $\gamma_s\to\boldsymbol{\lambda}_s^{\mathrm{comb}}\to A_k$ shows
    the paper's central claim: one post-SIC SNR estimate reused,
    without re-estimation, across all three mechanisms.}
  \label{fig:arch}
\end{figure*}

\begin{figure}[t]
  \centering
  \includegraphics[width=\columnwidth]{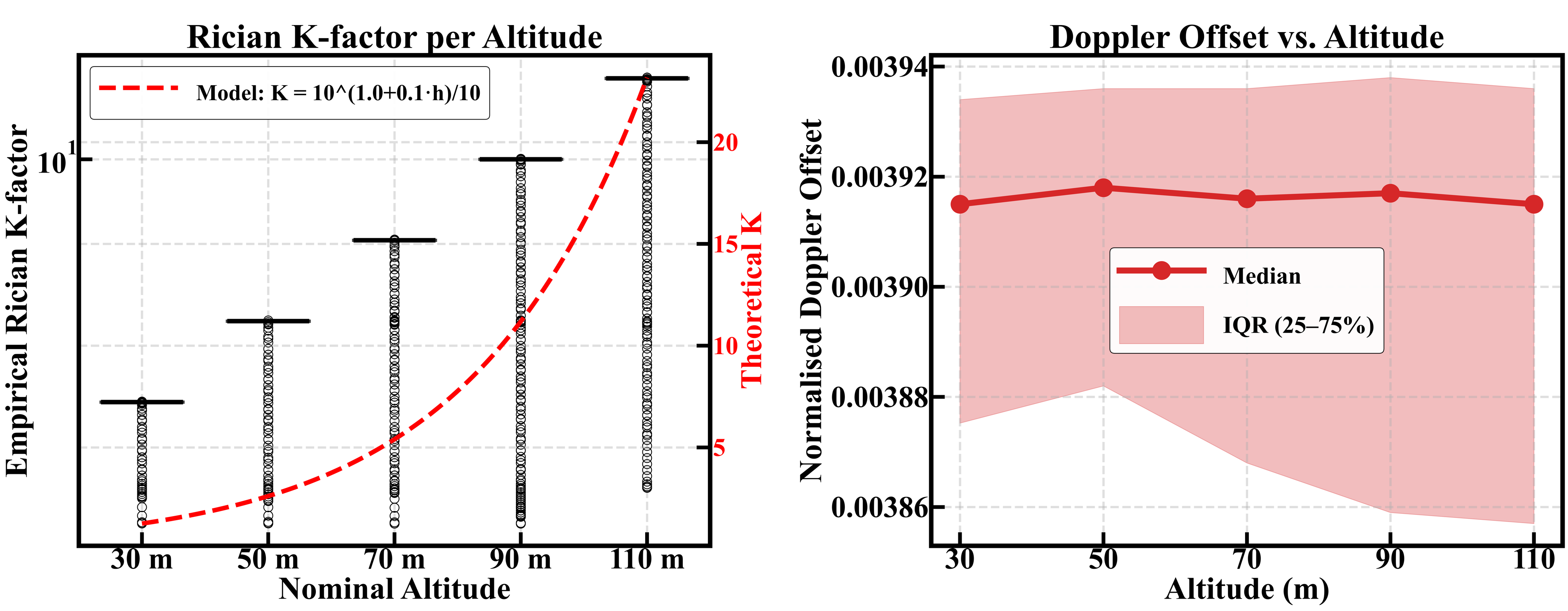}
  \caption{Empirical AERPAW statistics from $\Ntot=90{,}254$
    IQ samples. Left: measured $\Kf$ vs.\ altitude with the
    log-linear fit~\eqref{eq:kfactor} overlaid. Right: normalized
    Doppler offset $\nu_D$ vs.\ altitude, essentially flat, isolating
    $\Kf(h)$ as the dominant driver of the results in
    Sections~\ref{sec:eval}--\ref{sec:results}.}
  \label{fig:channel_stats}
\end{figure}

Figure~\ref{fig:arch} shows the end-to-end architecture: MIMO
transmitter, altitude-dependent channel, three \CPRT mechanisms, four
GPU stages, and performance outcomes, with one $\gamma_s$ estimate driving
all three mechanisms. Figure~\ref{fig:channel_stats} validates the
channel model against $\Ntot=90{,}254$ samples: $\Kf$ rises with
altitude while Doppler stays flat, isolating $\Kf(h)$ as the dominant
performance driver.

\section{Performance Evaluation}
\label{sec:eval}

With the protocol defined and the testbed described, the remaining
question is empirical: does routing $\gamma_s$ into all three
mechanisms actually outperform schemes that do not. This section sets
up that comparison.

\subsection{Baseline Protocols}
\label{sub:baselines}

Seven baselines, each re-implemented from its cited definition and
released in the accompanying repository~\cite{panjwani2026cprtrepo}:
GBN- and SR-ARQ~\cite{lin1983automatic}; HARQ-CC (Chase
combining)~\cite{chase1985code}; HARQ-IR (rate-compatible incremental
redundancy)~\cite{hagenauer1988rate}; LDPC-HARQ, combining incremental
redundancy with Gallager's LDPC
construction~\cite{gallager1962low,richardson2001capacity}; Fountain
codes (LT~\cite{luby2002lt} with Raptor degree
distribution~\cite{shokrollahi2006raptor}); and NC-ARQ, adapting
exclusive-OR (XOR) network coding~\cite{katti2008xors,%
ahlswede2000network} to a single-hop link. All share $K_{\max}=3$,
rate-1/2 coding, and $B=8{,}192$-bit payloads, and all run on the same
AERPAW recordings.

\subsection{Reliability: BER and PER}
\label{sub:reliability}

\begin{figure}[t]
  \centering
  \includegraphics[width=\columnwidth]{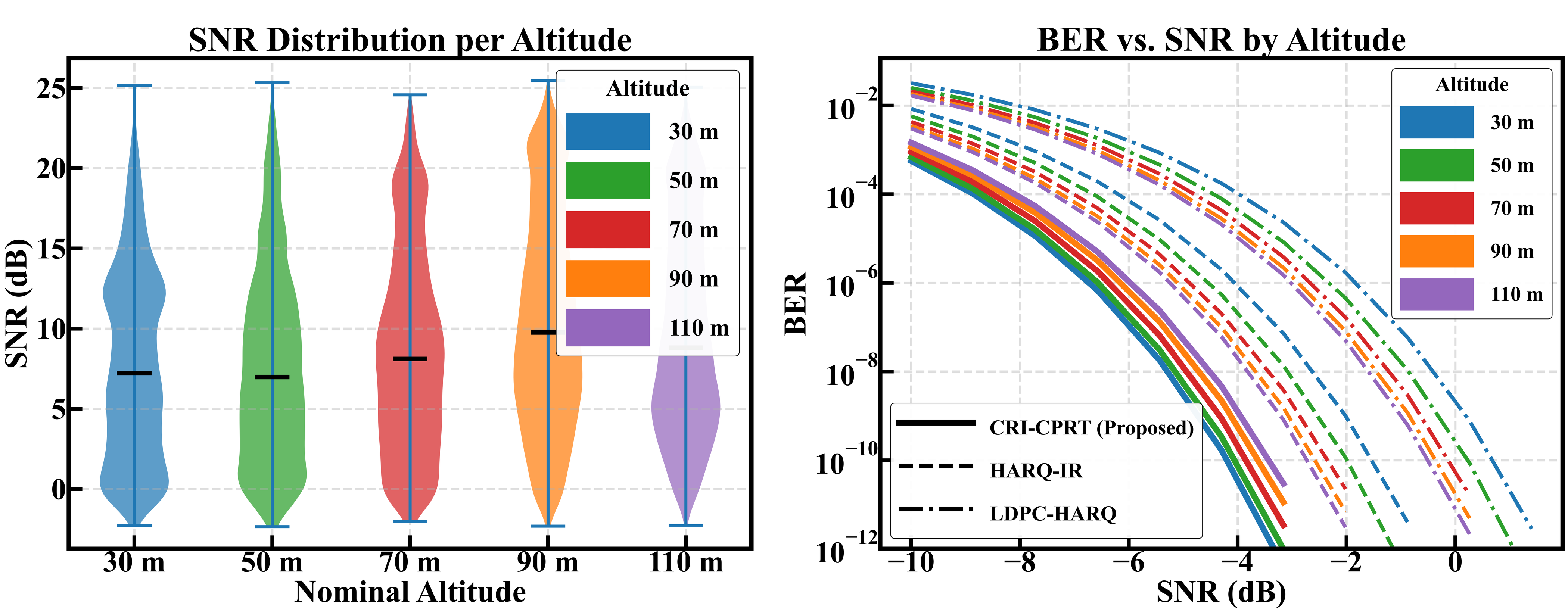}
  \caption{BER vs.\ SNR, one curve per scheme at each altitude. The
    five \CPRT curves are essentially coincident, confirming the
    altitude-invariant diversity order of
    Theorem~\ref{thm:diversity}; every baseline's curve shifts
    measurably with altitude instead.}
  \label{fig:snr_ber}
\end{figure}

\begin{figure}[t]
  \centering
  \includegraphics[width=0.70\columnwidth]{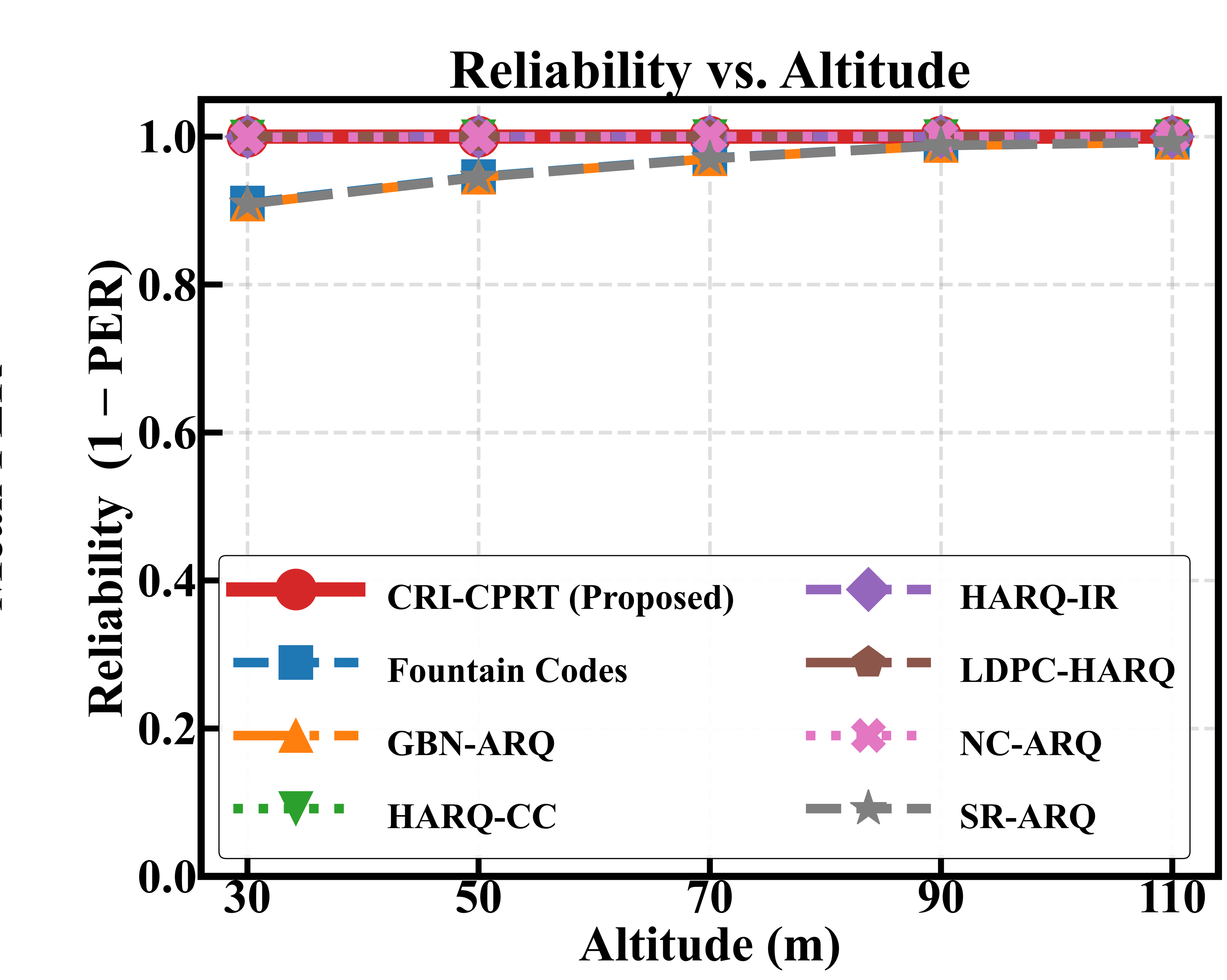}
  \caption{Packet reliability $1-\PER$ vs.\ altitude, all eight
    schemes. \CPRT holds near-unity reliability throughout; ARQ-class
    schemes degrade visibly at low altitude, and HARQ-IR recovers
    only once $\Kf$ is high.}
  \label{fig:reliability}
\end{figure}

Figure~\ref{fig:snr_ber}: all five \CPRT BER curves coincide across
altitude, the signature of altitude-invariant diversity
(Theorem~\ref{thm:diversity}), while every baseline shifts with
altitude; the same figure confirms Corollary~\ref{cor:ber_gap}, with
\CPRT reaching target BER at markedly lower SNR than LDPC-HARQ at
every altitude tested. Figure~\ref{fig:reliability}: \CPRT holds
near-unity packet reliability throughout; ARQ-class schemes lose
packets badly at low altitude, and HARQ-IR recovers only at high
altitude.

\subsection{Throughput and Latency}
\label{sub:tp_lat}

\begin{figure}[t]
  \centering
  \includegraphics[width=\columnwidth]{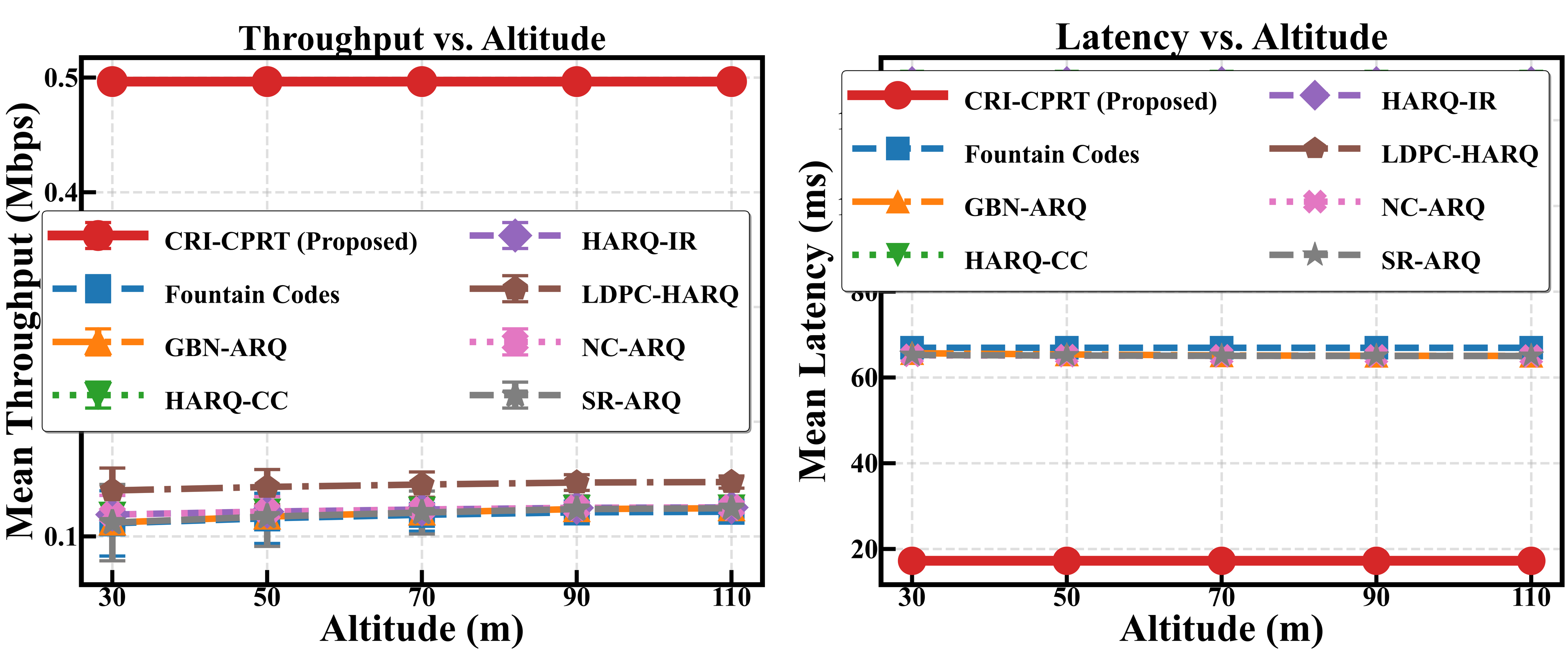}
  \caption{Mean throughput (top) and mean latency (bottom) vs.\
    altitude, all eight schemes. Dashed line marks
    $\taumax=20$~ms. \CPRT alone saturates at $T_{\max}=0.50$~Mbps
    while staying under the deadline at every altitude; every
    baseline fails at least one condition throughout.}
  \label{fig:tp_lat}
\end{figure}

\begin{figure}[t]
  \centering
  \includegraphics[width=0.952\columnwidth]{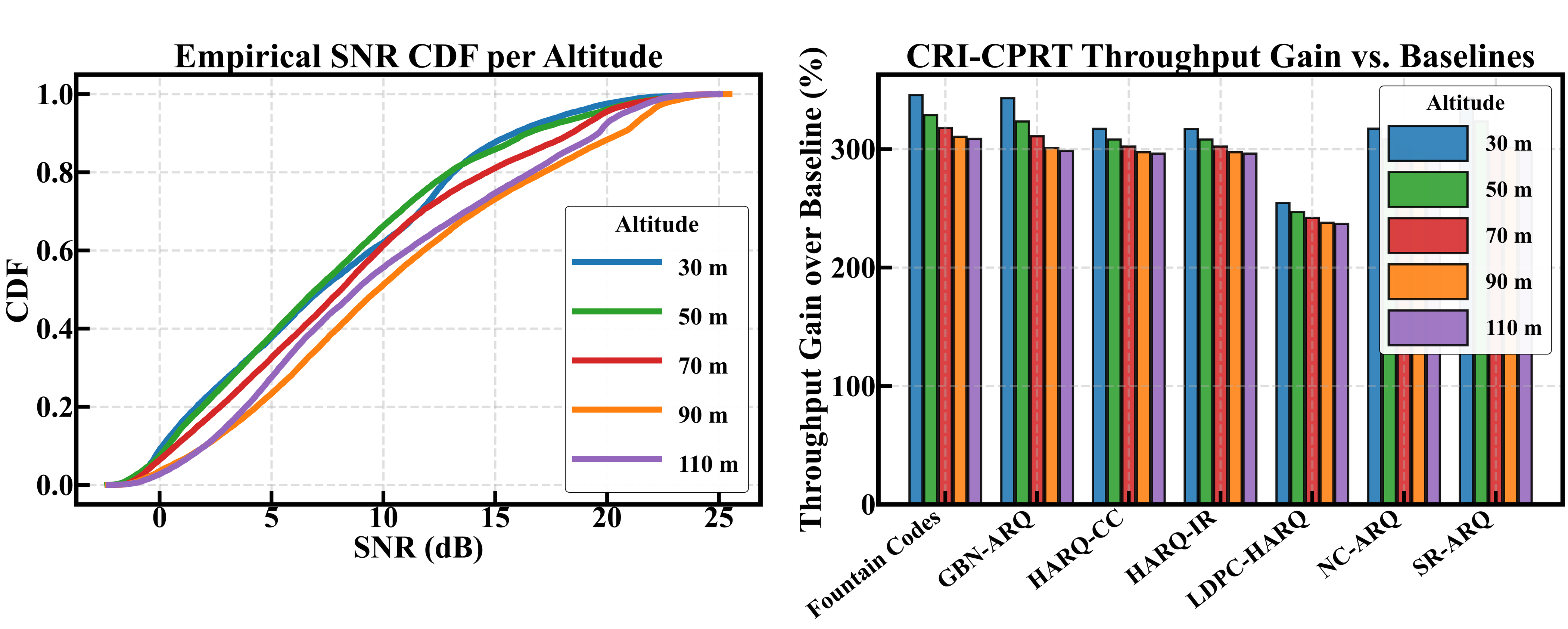}
  \caption{Left: empirical SNR CDFs at each altitude, narrowing as
    altitude increases. Right: \CPRT's throughput gain $G_b$
    (Table~\ref{tab:results}) over the best baseline per altitude,
    shrinking gradually as $\Kf$ compresses the inter-stream SNR
    spread but remaining substantial even at 110~m.}
  \label{fig:cdf_gains}
\end{figure}

Figure~\ref{fig:tp_lat} (top): \CPRT holds throughput flat at
$T_{\max}=0.50$~Mbps at every altitude; baselines degrade as fading
worsens near the ground. Figure~\ref{fig:tp_lat} (bottom): \CPRT is
the only scheme under the $\taumax=20$~ms deadline at every altitude.
HARQ-CC/IR exceed it by $6\times$+; LDPC-HARQ by $5\times$+; ARQ-class
by roughly $3\times$. The compounding cause is explained in
Section~\ref{sub:failure_analysis}. Figure~\ref{fig:cdf_gains}: the
\CPRT throughput gain shrinks gradually with altitude as $\Kf$
compresses the SNR spread, but a substantial gain persists even at
110~m from Mechanism~3's FEC efficiency alone.

\section{Comparative Results Analysis}
\label{sec:results}

\begin{figure*}[t]
  \centering
  \includegraphics[width=.65\textwidth]{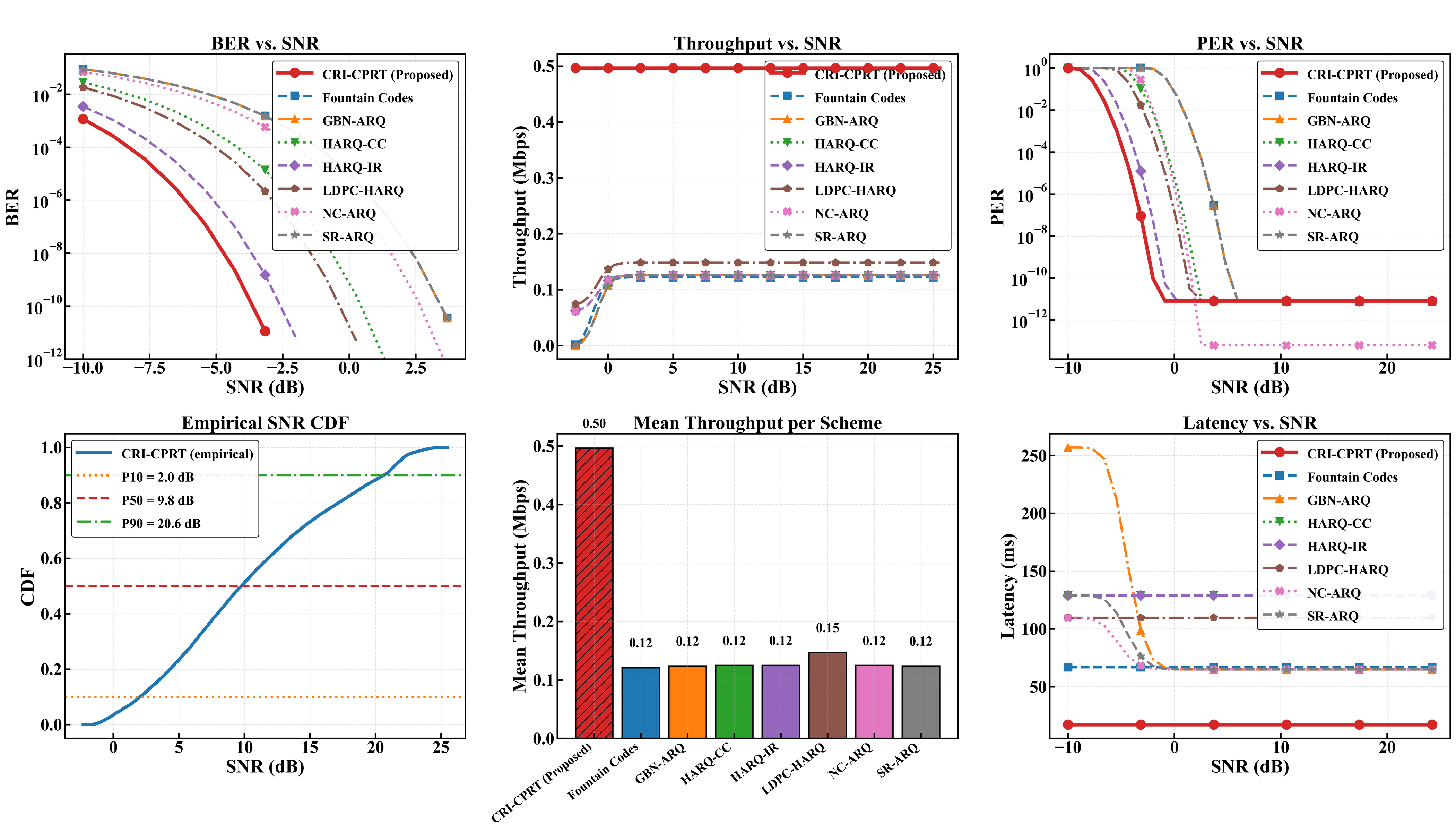}
  \caption{Six-panel diagnostics at $h=90$\,m ($N=19{,}598$, mean
  SNR $10.50$\,dB) for all eight schemes: BER, throughput, and PER
  versus SNR (top); SNR CDF, \CPRT per-baseline throughput gain, and
  latency versus SNR with $\taumax=20$~ms marked (bottom).
  \CPRT remains below the deadline across the full SNR range,
  including the low-SNR tail.}
  \label{fig:90m_deep}
\end{figure*}

The evaluation in Section~\ref{sec:eval} showed how each scheme
performs on its own; this section puts the numbers side by side to
quantify the gap. Table~\ref{tab:results}: \CPRT holds throughput at $0.4965$~Mbps
($<0.1\%$ variation) across all altitudes; LDPC-HARQ, the nearest
competitor, trails by $3.4$--$3.5\times$. The percentage throughput
gain of \CPRT over each baseline $b$, denoted $G_b$, is largest
against ARQ-class/Fountain schemes and smallest against LDPC-HARQ.
Table~\ref{tab:comp90m} (at $h=90$~m, the densest altitude): \CPRT
leads every metric, at $3.4\times$ LDPC-HARQ's throughput, $6.4\times$
lower latency, and PER $5.4\times$ below HARQ-IR and roughly nine
orders of magnitude below GBN-/SR-ARQ. Figure~\ref{fig:90m_deep}
confirms this across the full SNR range; Figure~\ref{fig:flightmap}
confirms it spatially: \CPRT throughput stays flat along the whole
flight path despite large SNR swings, the direct empirical signature
of Theorem~\ref{thm:iir_conv}. All raw and processed results
underlying Tables~\ref{tab:results} and~\ref{tab:comp90m} are
included in the released dataset~\cite{panjwani2026cprtrepo}.

\begin{table*}[t]
\centering
\caption{Verified mean throughput (Mbps), all eight schemes, five
  altitudes (upper block), and \CPRT's throughput gain $G_b$ over
  each baseline $b$ (lower block), $G_b =
  (\bar{T}_{\CPRT}/\bar{T}_{\mathrm{base}}-1)\times100\%$. Measured
  from $\Ntot=90{,}254$ AERPAW IQ samples
  (Section~\ref{sub:testbed}), baselines re-implemented at matched
  best-case parameters (Section~\ref{sub:baselines}).}
\label{tab:results}
\renewcommand{\arraystretch}{1.22}
\setlength{\tabcolsep}{0pt}
\begin{threeparttable}
\begin{tabular*}{\textwidth}{@{\extracolsep{\fill}}
  C{0.88cm}C{1.55cm}C{1.32cm}C{1.18cm}
  C{1.28cm}C{1.28cm}C{1.42cm}C{1.18cm}C{1.18cm}@{}}
\toprule
\multirow{2}{*}{\makecell{\textbf{Alt.}\\\textbf{(m)}}}
  & \multirow{2}{*}{\textbf{\CPRT}}
  & \makecell{\textbf{Fountain}\\\textbf{codes}}
  & \makecell{\textbf{GBN-}\\\textbf{ARQ}}
  & \makecell{\textbf{HARQ-}\\\textbf{CC}}
  & \makecell{\textbf{HARQ-}\\\textbf{IR}}
  & \makecell{\textbf{LDPC-}\\\textbf{HARQ}}
  & \makecell{\textbf{NC-}\\\textbf{ARQ}}
  & \makecell{\textbf{SR-}\\\textbf{ARQ}}\\
& & \multicolumn{7}{c}{\textit{Mean throughput (Mbps)}}\\
\midrule
 30 & \textbf{0.4965} & 0.1114 & 0.1121 & 0.1190 & 0.1190 & 0.1400 & 0.1190 & 0.1121 \\
 50 & \textbf{0.4965} & 0.1158 & 0.1173 & 0.1216 & 0.1216 & 0.1431 & 0.1216 & 0.1173 \\
 70 & \textbf{0.4965} & 0.1188 & 0.1208 & 0.1234 & 0.1234 & 0.1452 & 0.1234 & 0.1208 \\
 90 & \textbf{0.4965} & 0.1210 & 0.1238 & 0.1249 & 0.1249 & 0.1470 & 0.1249 & 0.1238 \\
110 & \textbf{0.4965} & 0.1215 & 0.1246 & 0.1253 & 0.1253 & 0.1474 & 0.1253 & 0.1246 \\
\midrule
\multicolumn{9}{l}{\textit{$G_b$ (\%)}}\\[1pt]
 30 & --- & $+345.6$ & $+343.1$ & $+317.2$ & $+317.1$ & $+254.5$ & $+317.3$ & $+343.1$ \\
 50 & --- & $+328.8$ & $+323.4$ & $+308.2$ & $+308.1$ & $+246.9$ & $+308.2$ & $+323.4$ \\
 70 & --- & $+317.8$ & $+310.9$ & $+302.3$ & $+302.2$ & $+241.9$ & $+302.3$ & $+310.9$ \\
 90 & --- & $+310.4$ & $+301.0$ & $+297.4$ & $+297.4$ & $+237.8$ & $+297.4$ & $+301.0$ \\
110 & --- & $+308.7$ & $+298.6$ & $+296.2$ & $+296.2$ & $+236.8$ & $+296.2$ & $+298.6$ \\
\bottomrule
\end{tabular*}
\begin{tablenotes}[flushleft]\small
  \item \textbf{Bold}: best per row (always \CPRT). Mean latencies:
  \CPRT: $\mathbf{17.25}$\,ms (within $\taumax$); HARQ-CC/IR:
  $129$\,ms; LDPC-HARQ: $109.65$\,ms; Fountain codes: $66.92$\,ms;
  ARQ-class: $\approx65$\,ms. \CPRT is the only scheme satisfying
  $\bar{\tau}\leq\taumax$ at every altitude.
\end{tablenotes}
\end{threeparttable}
\end{table*}

\begin{table}[t]
\centering
\caption{Four-metric comparison at $h=90$\,m, the densest altitude
  ($N=19{,}598$; mean SNR $10.50$\,dB). \CPRT leads on every
  column; no baseline leads on any.}
\label{tab:comp90m}
\renewcommand{\arraystretch}{1.22}
\begin{threeparttable}
\setlength{\tabcolsep}{2.5pt}
\small
\begin{tabular}{@{}L{1.92cm}C{1.12cm}C{1.10cm}C{1.60cm}C{1.10cm}@{}}
\toprule
\rowcolor{headgray}
\textbf{Scheme} & $\bar{T}$ (Mbps) & $\bar{\tau}$ (ms) & $\PER$ & $1-\PER$\\
\midrule
\rowcolor{rowgray}
\textbf{\CPRT} & \textbf{0.4965} & \textbf{17.25}
  & $\mathbf{8.24\!\times\!10^{-12}}$ & $\bm{\approx\!1}$\\[1pt]
Fountain codes & 0.1210 & 66.92  & $1.18\!\times\!10^{-2}$  & 0.9882 \\
GBN-ARQ   & 0.1238 & 65.05  & $1.21\!\times\!10^{-2}$  & 0.9879 \\
HARQ-CC   & 0.1249 & 129.00 & $1.24\!\times\!10^{-5}$  & 0.9999 \\
HARQ-IR   & 0.1249 & 129.00 & $4.46\!\times\!10^{-11}$ & $\approx\!1$ \\
LDPC-HARQ & 0.1470 & 109.65 & $8.43\!\times\!10^{-7}$  & $\approx\!1$ \\
NC-ARQ    & 0.1249 & 65.01  & $1.42\!\times\!10^{-5}$  & 0.9999 \\
SR-ARQ    & 0.1238 & 65.02  & $1.21\!\times\!10^{-2}$  & 0.9879 \\
\bottomrule
\end{tabular}
\begin{tablenotes}[flushleft]\small
  \item Empirical SNR deciles: $P_{10}=2.0$\,dB, $P_{50}=9.8$\,dB,
  $P_{90}=20.6$\,dB.
\end{tablenotes}
\end{threeparttable}
\end{table}

\section{Discussion}
\label{sec:discussion}

The results above establish that \CPRT wins; this section explains
why the baselines lose, why \CPRT's own parameters are set where they
are, how the design scales, and where its assumptions stop holding.

\subsection{Why Each Baseline Fails}
\label{sub:failure_analysis}

HARQ-class schemes model the link as one scalar stream. On a
$4\times4$ link, the retransmission event is the union of four
independent CRC failures, so latency scales with $N_s$ in a way the
original scalar analysis never anticipated~\cite{caire2001throughput,%
wicker1995error}. Placing SIC before retransmission (Mechanism~1)
restores the scalar-stream assumption those schemes need. ARQ-class
schemes discard soft information, so each low-SNR retransmission
costs a full round trip; three-plus rounds become common below 70~m.
Fountain codes and NC-ARQ have a heavy-tailed decoding threshold that
misses the deadline by design in a fraction of cases.

\subsection{Parameter Sensitivity}
\label{sub:tradeoffs}

$\mu=0.1$ is the smallest step size meeting
Theorem~\ref{thm:iir_conv}'s convergence requirement without
unnecessary oscillation. $K_{\max}=3$ leaves headroom within
$\taumax=20$~ms for IIR convergence and pipeline overhead once
$3\times T_{\mathrm{slot}}=6$~ms of retransmission is spent; residual
error after three attempts is already vanishing under
Theorem~\ref{thm:diversity}.

\begin{figure*}[t]
  \centering
  \includegraphics[width=0.57\textwidth,keepaspectratio]{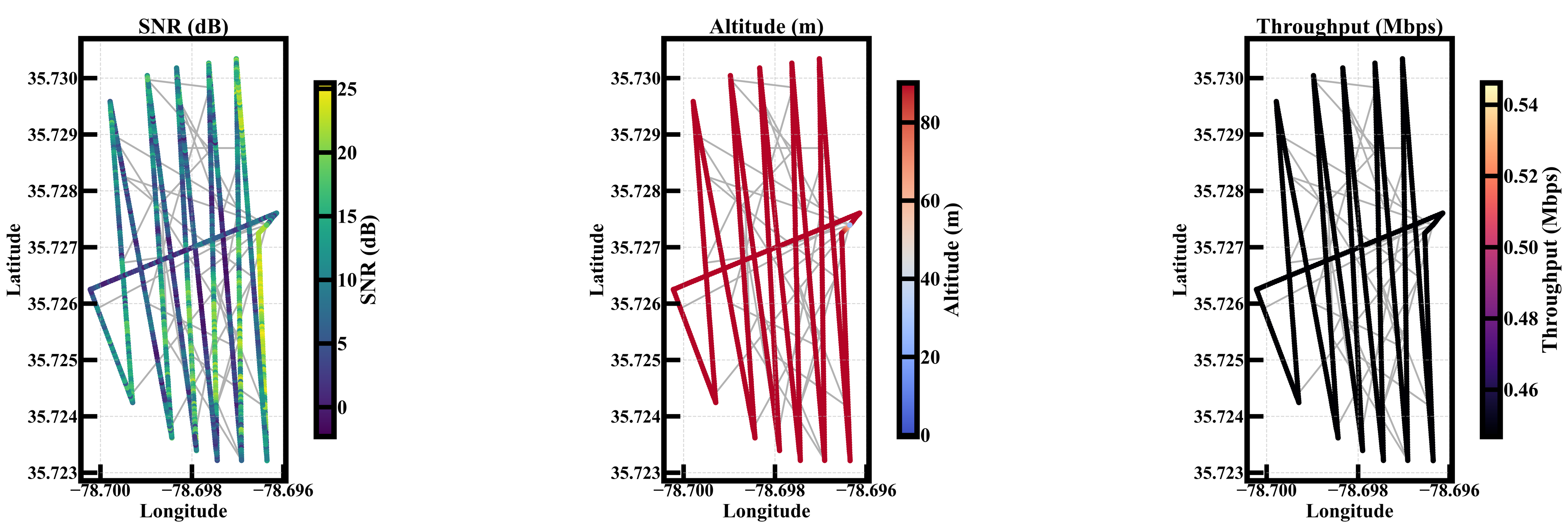}
  \caption{\CPRT along the full flight trajectory at $h=90$\,m:
    per-waypoint SNR (left), GPS altitude confirming the vehicle held
    90\,m throughout (center), and \CPRT throughput (right), which
    stays at ceiling $T_{\max}$ despite the heading-dependent SNR
    swings in the left panel, the spatial signature of
    Theorem~\ref{thm:iir_conv}.}
  \label{fig:flightmap}
\end{figure*}

\subsection{Scalability}
\label{sub:scalability}

SIC dominates pipeline cost at $\mathcal{O}(N_s^2K_{\mathrm{sc}})$
(Proposition~\ref{prop:complexity}, Appendix~\ref{app:complexity}).
Scaling to $8\times8$ MIMO quadruples Stage-3 cost; the other three
stages are $N_s$-independent, so the pipeline stays within budget
provided SIC is pipelined rather than sequential.

\subsection{Limitations}
\label{sub:limitations}

\CPRT assumes per-slot channel estimates; at 3.55~GHz and AERPAW UAV
speeds, coherence time comfortably exceeds $T_{\mathrm{slot}}=2$~ms.
Millimeter-wave deployment would require within-slot pilots. The
altitude-to-$\Kf$ fit~\eqref{eq:kfactor} was derived from a
single fixed-wing platform at a single location; different
multi-rotor rotor-wash dynamics or increased scatter in an urban
environment would affect~\eqref{eq:kfactor}. Since the IIR controller
estimates~$\Kf$ via~$\widehat{\BER}_k$ , \CPRT
self-calibrates to some degree, but should be re-calibrated when
operating on substantially different platforms or in different
environments.

\section{Conclusion}
\label{sec:conclusion}

Having traced that idea from system model through protocol design to
measured results, the closing question is what it amounts to for
dependability. The post-SIC SNR $\gamma_s$ has always been computed
by MIMO receivers; \CPRT is the first protocol to route it, in the
same slot, into all three decisions that govern reliability under a
changing channel: cancellation order, retransmission-combining
weight, and FEC redundancy. That single routing choice turns three
separate reliability problems, namely robust decoding under interference,
bounded retransmission latency, and efficient FEC overhead, into one
problem with one solution, which is why \CPRT is the only scheme in
Table~\ref{tab:scheme_gap} satisfying all four properties a
dependable A2G protocol requires jointly.

Three theorems underpin the reliability result: SNR-descending SIC
maximizes sum capacity (Theorem~\ref{thm:sic_opt}, visible in
Fig.~\ref{fig:snr_ber}); each retransmission adds one diversity
order, directly bounding pairwise error probability
(Theorem~\ref{thm:diversity}, visible in Fig.~\ref{fig:90m_deep});
the IIR filter converges geometrically, bounding steady-state
redundancy drift (Theorem~\ref{thm:iir_conv}, visible in
Figs.~\ref{fig:tp_lat} and~\ref{fig:flightmap}). Together they hold
throughput at its ceiling at every altitude, meet the latency
deadline where every baseline fails it, and push PER below
$10^{-11}$ where the best ARQ-class baseline sits above $10^{-2}$, a
reliability margin, not merely a performance one, and one that holds
by construction rather than by post hoc tuning to any single
altitude.

The altitude-to-$\Kf$ fit is ready for BVLOS reliability and
link-budget tools, and the four-stage GPU pipeline is reproducible on
any AERPAW-class platform; the complete implementation is public at
the repository cited on the title page~\cite{panjwani2026cprtrepo}.
Natural extensions, including $8\times8$ MIMO via a pipelined SIC kernel,
multi-cell interference for urban air corridors, and recalibration
for multi-rotor or millimeter-wave deployments, fit directly into
the same causal chain without modification, and each is a natural
next step toward a general reliability framework for altitude-varying
A2G links.

\appendices
\section{Analytical BER Approximation}
\label{app:ber}

For rate-$R_c=1/2$ convolutional coding, free distance $d_f=10$,
quadrature phase-shift keying (QPSK) modulation, and Rician flat
fading, the leading union-bound term gives~\cite{proakis2008digital}
\begin{equation}
  \BER(\gamma,\Kf) \approx
    \Bigl(\tfrac{1+\Kf}{1+\Kf+\gamma d_f}\Bigr)
    \exp\!\Bigl(\tfrac{-\gamma d_f \Kf}{1+\Kf+\gamma d_f}\Bigr).
  \label{eq:ber_approx}
\end{equation}
This closed form lets $\widehat{\BER}_k$ be evaluated directly from
$\gamma_s$, keeping Stage-4 cost at $\mathcal{O}(1)$ per slot.

\section{Per-Slot Computational Complexity}
\label{app:complexity}

\begin{proposition}[Per-Slot CMAC Count]
\label{prop:complexity}
Total per-slot CMAC count is $\mathcal{O}(N_s^2K_{\mathrm{sc}})$,
dominated by Stage-3 SIC, independent of combining depth
$i\leq K_{\max}$.
\end{proposition}
\begin{proof}
Stage~1: $\mathcal{O}(K_{\mathrm{sc}}\log_2K_{\mathrm{sc}})$.
Stage~2: $\mathcal{O}(K_{\mathrm{sc}})$.
Stage~3: $\mathcal{O}(N_s^2K_{\mathrm{sc}})$, dominant; LLR combining
is GPU-parallelized. Stage~4: $\mathcal{O}(1)$.
\end{proof}

\section*{Data and Code Availability}
The \CPRT implementation, the seven re-implemented baselines, GPU
receiver kernels, and the processed AERPAW IQ recordings used to
generate every table and figure in this paper are publicly available
at \url{https://github.com/JAYNILiiits/CRI-CPRT}~\cite{panjwani2026cprtrepo}.

\section*{Acknowledgment}

The authors utilized Claude (Anthropic) and GPT (OpenAI) for
debugging assistance, minor language editing, and troubleshooting
Python code used for figure generation. All technical content,
analysis, and conclusions are solely the authors' own. The authors
reviewed, tested, and validated all AI-assisted suggestions and code.
\IEEEtriggeratref{15}

\balance
\end{document}